\documentclass[preprint,number,times]{elsarticle}

\usepackage{amssymb}
\usepackage{amsmath}
\usepackage{booktabs}
\usepackage{lineno}
\usepackage{xcolor}
\usepackage{hyperref}

\usepackage{lineno}

\begin{document}

\begin{frontmatter}

\title{Wake potentials and impedance of a sawtooth-corrugated round beam pipe}

\author[bnl]{Xiaofeng Gu}
\ead{xgu@bnl.gov}
\author[bnl]{Alexei Blednykh}
\author[bnl]{Gang Wang}
\author[bnl]{Michael Blaskiewicz}
\author[bnl]{Md Wahidur Rahman}

\address[bnl]{Brookhaven National Laboratory,
Upton, NY 11973, USA}

\begin{abstract}
The longitudinal and transverse dipole wake potentials and 
impedances of a sawtooth-corrugated round beam pipe are 
investigated analytically and numerically. A closed-form 
approximation for the effective inductive depth of a periodic 
sawtooth profile is compared with the independent 
triangular-mask approximation. Numerical calculations are 
performed using the time-domain electromagnetic codes ECHOz1 
and ECHOz2 for a beam pipe with a radius of $b=40\,\mathrm{mm}$, 
a corrugation depth of $h=50\,\mu\mathrm{m}$, and a period of 
$g=500\,\mu\mathrm{m}$. The longitudinal and transverse dipole 
wake potentials calculated for a Gaussian bunch with an rms 
length of $7\,\mathrm{mm}$ are compared with the corresponding 
analytical expressions. The frequency dependence of the real 
and imaginary parts of the longitudinal and transverse dipole 
impedances is examined, and the applicability of the inductive 
approximation is assessed. The longitudinal loss factor, 
which vanishes in the purely inductive regime, and the 
transverse dipole kick factor are 
evaluated analytically and numerically. The dependence of 
the wake potentials on the corrugated length is investigated 
by varying the number of corrugation periods.
\end{abstract}

\begin{keyword}
sawtooth surface \sep wake potentials \sep beam coupling impedance 
\end{keyword}

\end{frontmatter}

\section{Introduction}\label{sec:introduction}

Geometrical perturbations of the inner surface of an accelerator vacuum chamber generate electromagnetic wake potentials that contribute to the longitudinal and transverse beam coupling impedances. Analytical models have been developed to describe the impedance of small obstacles, surface roughness, and periodic corrugations under various geometrical and frequency-domain approximations. Benchmarking numerical wake potential calculations against these analytical models is important for assessing their accuracy and range of applicability.

\begin{figure*}[!ht]
    \centering
    \includegraphics[width=\textwidth]
    {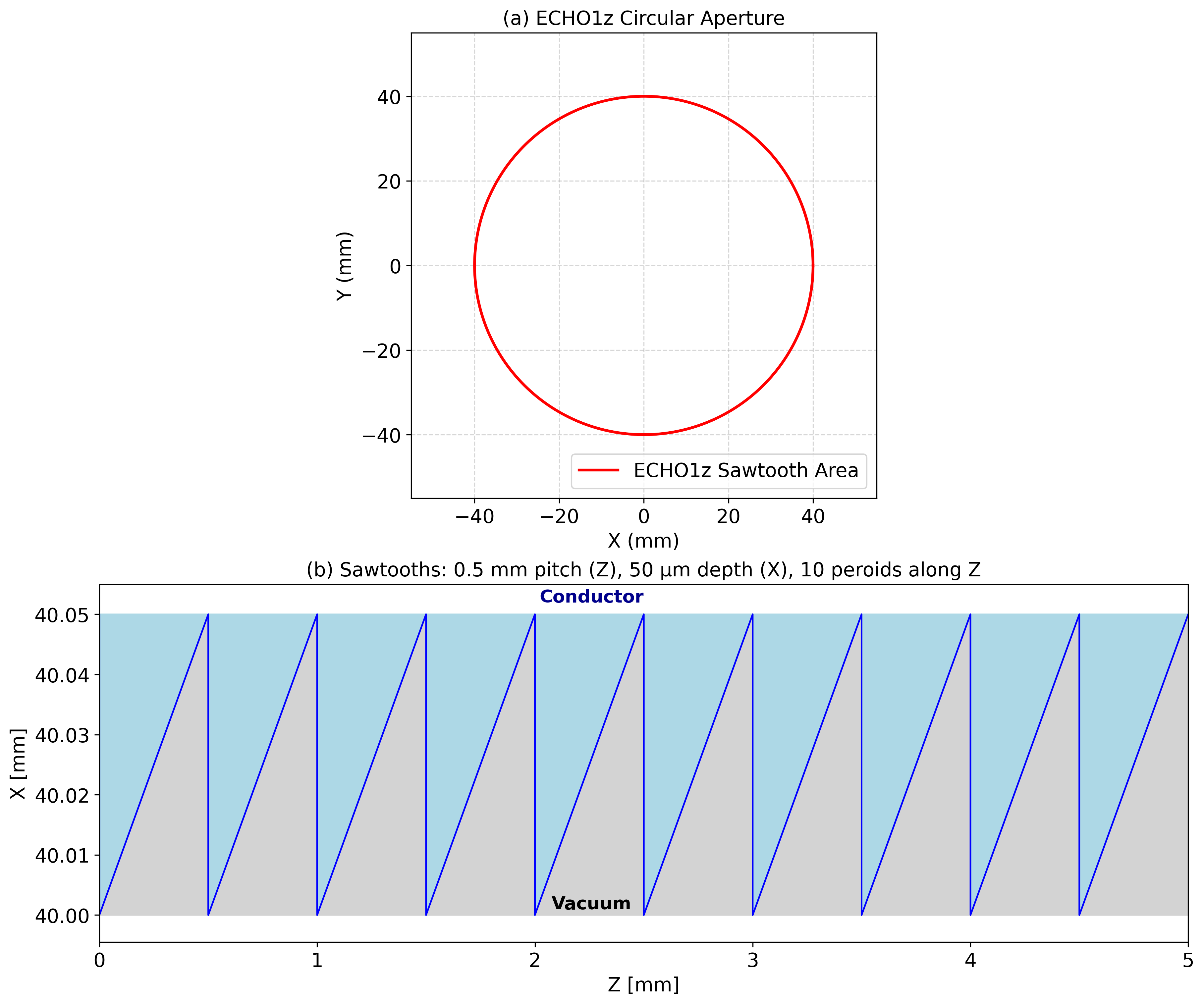}
    \caption{Reference geometry of the axisymmetric sawtooth-corrugated beam pipe: (a) circular cross section in the $x$--$y$ plane with a radius of $b=40\,\mathrm{mm}$ and (b) longitudinal cross section showing the sawtooth profile with a period of $g=500\,\mu\mathrm{m}$ and a full radial depth of $h=50\,\mu\mathrm{m}$. Ten corrugation periods over a longitudinal distance of $5\,\mathrm{mm}$ are shown for illustration.}
    \label{fig:combined_ECHOz1_sawtooth_triangular}
\end{figure*}

The purpose of this note is to benchmark numerical wake potential and impedance
calculations against low-frequency analytical approximations for an
axisymmetric beam pipe with sawtooth corrugations. The reference geometry,
illustrated in Fig.~\ref{fig:combined_ECHOz1_sawtooth_triangular} and
summarized in Table~\ref{tab:geometry}, consists of a circular vacuum chamber
with a radius of $b=40\,\mathrm{mm}$, a full corrugation depth of
$h=50\,\mu\mathrm{m}$, and a longitudinal period of $g=500\,\mu\mathrm{m}$.
The numerical calculations are performed for a Gaussian bunch with an rms
length of $\sigma_z=7\,\mathrm{mm}$ and a structure consisting of
$N=20$ corrugation periods, corresponding to a total corrugated length of
$\ell=10\,\mathrm{mm}$.

The analytical treatment is based on two effective-inductive-depth models: the
independent triangular-mask approximation of Stupakov~\cite{Stupakov1998_SmallObstacles}
and a periodic-corrugation approximation based on the effective-depth formalism
for small periodic corrugations~\cite{Stupakov2012Surface,Gluckstern1997Impedances}.
The corresponding longitudinal impedance and wake potential are derived in the
low-frequency limit. The transverse dipole impedance and wake potential are then
estimated from the longitudinal ones using the approximate relation
$Z_\perp \simeq 2Z_\parallel/(kb^2)$~\cite{Gluckstern1997Impedances}. The loss and
kick factors are obtained by integrating the wake potentials weighted by the
Gaussian longitudinal bunch distribution.

Numerical calculations of the longitudinal and transverse dipole wake potentials are performed using the time-domain electromagnetic codes ECHOz1 and ECHOz2, respectively. ECHOz1 calculates the longitudinal wake potential by solving Maxwell's equations for a relativistic electron bunch traveling along the symmetry axis of an axisymmetric, perfectly conducting structure~\cite{Zagorodnov2003}. ECHOz2 calculates wake potentials in rotationally symmetric conducting structures by decomposing the bunch excitation and electromagnetic fields into azimuthal harmonics. The transverse dipole wake potential is obtained from the $m=1$ harmonic, with the source-offset dependence factored out of the reported wake coefficient~\cite{Zagorodnov2005}.

\section{Sawtooth-corrugated round beam pipe}\label{sec:geometry}

Figure~\ref{fig:combined_ECHOz1_sawtooth_triangular}(a) shows the circular aperture in the $x$--$y$ plane, with a nominal bore radius of $b=40\,\mathrm{mm}$. Figure~\ref{fig:combined_ECHOz1_sawtooth_triangular}(b) shows a longitudinal section over $0\leq z\leq5\,\mathrm{mm}$, containing ten right-triangular corrugation periods. Each period has a longitudinal length of $g=500\,\mu\mathrm{m}$ and a full radial depth of $h=50\,\mu\mathrm{m}$. One face is perpendicular to the longitudinal axis, while the inclined face forms an angle of
\begin{equation}
    \theta=\tan^{-1}\left(\frac{h}{g}\right)
    \approx5.7^\circ
\end{equation}
with the longitudinal axis.

The vacuum and conductor regions are indicated in light gray and light blue, respectively. The metallic walls are assumed to be perfectly conducting in the numerical calculations. The electron bunch propagates along the positive $z$ direction, as defined by the sawtooth orientation shown in Fig.~\ref{fig:combined_ECHOz1_sawtooth_triangular}(b).

The geometrical parameters used in the analytical and numerical calculations are summarized in Table~\ref{tab:geometry}. Although ten corrugation periods are shown in the figure for illustration, the reference numerical model consists of 20 periods, corresponding to a total corrugated length of $\ell=10\,\mathrm{mm}$.

\begin{table}[htbp]
    \centering
    \caption{Geometrical parameters of the sawtooth-corrugated 
    beam pipe.}
    \label{tab:geometry}
    \begin{tabular}{lll}
        \toprule
        Parameter & Symbol & Value \\
        \midrule
        Nominal bore radius 
            & $b$ & $40\,\mathrm{mm}$ \\
        Full corrugation depth 
            & $h$ & $50\,\mu\mathrm{m}$ \\
        Longitudinal period 
            & $g$ & $500\,\mu\mathrm{m}$ \\
        Depth-to-period ratio 
            & $h/g$ & $0.1$ \\
        Corrugation ramp angle 
            & $\theta$ & $5.7^\circ$ \\
        Number of corrugation periods 
            & $N$ & $20$ \\
        Corrugated length 
            & $\ell=Ng$ & $10\,\mathrm{mm}$ \\
        \bottomrule
    \end{tabular}
\end{table}

\section{Analytical model}\label{sec:corrugated_walls}

Analytical models of roughness and corrugation impedance have been developed
for a variety of wall profiles~\cite{Stupakov1998_SmallObstacles,
Stupakov2000_SurfaceRoughness, Bane2006_SubPicosecondWakefields,
Stupakov2012Surface, BaneStupakov2012_Dechirper,
BaneStupakov2014_RoughnessTolerances}. In this section the low-frequency
longitudinal impedance of the sawtooth wall is expressed through an effective
inductive depth, from which the longitudinal and transverse dipole wake potentials, 
the loss factor, and the kick factor follow.



\subsection{Impedance and Wake Potential}\label{sec:corrugated_walls_Summary}

For long bunches, a small wall corrugation, $\sigma_z \gg g$, a small
wall corrugation acts as a purely inductive element. With the time dependence
$e^{-i\omega t}$, the longitudinal impedance of a corrugated section of length
$\ell$ is
\begin{equation}
Z_\parallel=-i\,\omega\,L,
\qquad
L=\frac{\mu_0\,\ell\,\mathcal{A}}{2\pi b},
\label{eq:inductance}
\end{equation}

where $L$ is the inductance of the corrugated section,
$\mu_0=Z_0/c$ is the vacuum permeability, $b$ is the beam-pipe radius, and
$\mathcal{A}$ is the effective inductive depth of the corrugation.
The effective depth $\mathcal{A}$ is the distance between the mean wall
position seen by the magnetic field and the apparent wall position seen by the
electric field~\cite{Gluckstern1997Impedances,Stupakov2012Surface}; it depends
only on the shape of the corrugation profile.
Equation~\eqref{eq:inductance} gives the inductance directly from the
imaginary part of the longitudinal impedance,
\begin{equation}
-\frac{\operatorname{Im} Z_\parallel}{\omega}
= L
= \frac{Z_0\,\ell\,\mathcal{A}}{2\pi b\,c}.
\label{eq:longitudinal_impedance_effective_depth}
\end{equation}

For the triangular-mask approximation and the periodic approximation, the
effective inductive depths are given, respectively, by
\begin{equation}
\mathcal{A}_{\triangle}
=\frac{4h^2\ln 2}{\pi g},
\label{eq:inductive_depth_triangle}
\end{equation}
and
\begin{equation}
\mathcal{A}_{\mathrm{PA}}
=\frac{h^2}{\pi g}
\left[\ln\left(\frac{g}{h}\right)+\frac{1}{2}\right].
\label{eq:inductive_depth_PA}
\end{equation}
Here $\mathcal{A}_{\triangle}$ follows from Eq.~(56) of
Ref.~\cite{Stupakov1998_SmallObstacles} for an isolated triangular mask in the
small-angle limit, multiplied by the number of teeth $N=\ell/g$; it neglects the
interaction between adjacent teeth and assumes small wall slopes on both faces.
$\mathcal{A}_{\mathrm{PA}}$ is a closed-form approximation, obtained in this work,
to the effective depth of the periodic sawtooth profile including the vertical
face, with the constant $1/2$ fitted to a numerical solution of the periodic
electrostatic problem.

Using the geometric parameters listed in Table~\ref{tab:geometry}, we obtain
\begin{equation}
\mathcal{A}_{\triangle}\approx4.41\,\mu\mathrm{m},
\qquad
\mathcal{A}_{\mathrm{PA}}\approx4.46\,\mu\mathrm{m}.
\label{eq:inductive_depth_values}
\end{equation}

The inductive approximation requires $\sigma_z \gg g$ and bunch-spectrum
frequencies well below the synchronous-mode resonance,
$f_r=(c/2\pi)\sqrt{2/(b\mathcal{A})}\approx160\,\mathrm{GHz}$ for either
model~\cite{Stupakov2012Surface}.
Both conditions are satisfied here: $\sigma_z/g=14$ and
$f_\sigma=c/(2\pi\sigma_z)\approx6.8\,\mathrm{GHz}\ll f_r$.

For a purely inductive impedance, the longitudinal wake potential of a
Gaussian bunch is proportional to the derivative of the line density,
\begin{equation}
W_\parallel(s) = -c^2 L\,\lambda'(s),
\qquad
\lambda(s)=\frac{1}{\sqrt{2\pi}\,\sigma_z}\,e^{-s^2/2\sigma_z^2},
\label{eq:long_wake}
\end{equation}
where $L$ is given by Eq.~\eqref{eq:inductance}, $\sigma_z$ is the rms bunch
length, and $s$ is measured from the bunch center (positive towards the bunch
head). The wake is antisymmetric in $s$ and reaches its maximum magnitude at
$s=\pm\sigma_z$,
\begin{equation}
|W_\parallel|_{\max}=\frac{c^2 L}{\sqrt{2\pi e}\,\sigma_z^2}.
\label{eq:long_wake_max}
\end{equation}
Here $e\approx2.718$ is Euler's number, so that $\sqrt{2\pi e}\approx4.133$. 
Since $W_\parallel(s)$ is inductive (antisymmetric), the
loss factor $k_\parallel=\int\lambda W_\parallel\,ds$ vanishes in the
inductive approximation.

For a small axisymmetric wall perturbation at frequencies below the beam-pipe
cutoff, the transverse dipole impedance follows from the longitudinal one
through the relation of Gluckstern and Kurennoy~\cite{Gluckstern1997Impedances},
$Z_\perp = 2Z_\parallel/(kb^2)$. With Eq.~\eqref{eq:inductance} this gives the
frequency-independent impedance
\begin{equation}
Z_\perp = -i\,\frac{2cL}{b^2}
= -i\,\frac{Z_0\,\ell\,\mathcal{A}}{\pi b^3}.
\label{eq:transverse_impedance}
\end{equation}
The corresponding dipole wake potential follows the bunch profile, with its
maximum at $s=0$,
\begin{equation}
W_\perp^D(s) = c\,|\operatorname{Im}Z_\perp|\,\lambda(s),
\qquad
|W_\perp^D|_{\max}=\frac{c\,|\operatorname{Im}Z_\perp|}{\sqrt{2\pi}\,\sigma_z}.
\label{eq:wake_potential_dipole}
\end{equation}
The dipole kick factor is
\begin{equation}
k_\perp^D=\frac{1}{\pi}\int_0^\infty |\operatorname{Im}Z_\perp(\omega)|\,
e^{-\omega^2\sigma_z^2/c^2}\,d\omega
=\frac{c\,|\operatorname{Im}Z_\perp|}{2\sqrt{\pi}\,\sigma_z}
=\frac{Z_0\,c\,\ell\,\mathcal{A}}{2\pi^{3/2}\,b^3\,\sigma_z},
\label{eq:kick_factor}
\end{equation}
so that $|W_\perp^D|_{\max}=\sqrt{2}\,k_\perp^D$.

\section{Comparison with simulations}\label{sec:corrugated_walls_Simuilation}

\begin{figure*}[!ht]
\centering
\includegraphics*[width=\textwidth]{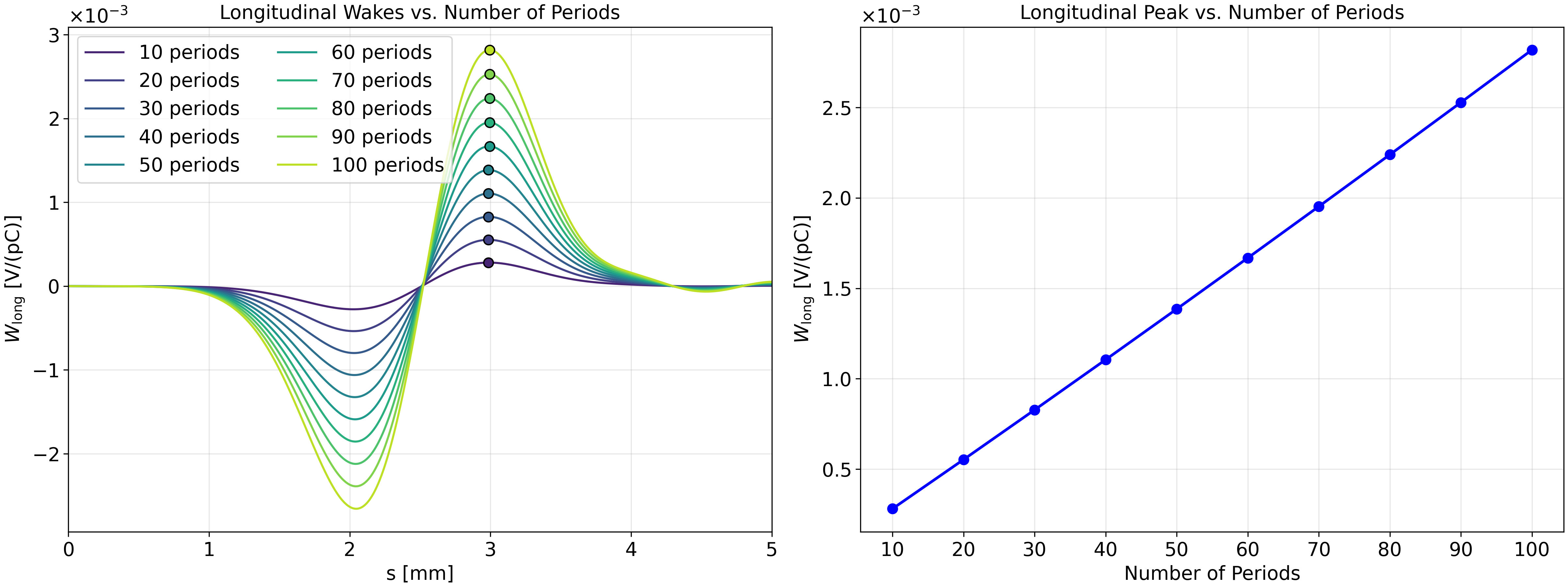}
\caption{Longitudinal wake potential scan across period counts from 10 to 100 for a $500\,\mu\mathrm{m}$ period structure. (a) Longitudinal wake potential $W_{\mathrm{long}}$ versus longitudinal coordinate $s$, with markers indicating the peak extracted within $s \in [2, 5]\,\mathrm{mm}$. (b) Extracted longitudinal peak wake versus number of periods.}
\label{fig:Longitudinal_Wakes_1x2_Periods_Scan}
\end{figure*}

Fig.~\ref{fig:Longitudinal_Wakes_1x2_Periods_Scan} shows the longitudinal wake potential $W_{\mathrm{long}}$ as a function of longitudinal coordinate $s$ across $10$ to $100$ periods in panel~(a), with markers denoting the peak values evaluated over $s \in [2, 45]\,\mathrm{mm}$, and the resulting peak amplitude versus period count in panel~(b). These simulations from 10 to 100 periods show that the wake potentials scale linearly with the corrugated length.

Therefore, to save simulation time, the longitudinal and transverse dipole wake potentials of the 20-period reference structure were computed with ECHOz1 and ECHOz2, respectively, for a Gaussian bunch with $\sigma_z=7\,\mathrm{mm}$ and a mesh size of $20\,\mu\mathrm{m}$. 

\subsection{Impedance and wake potential}

\begin{figure*}[!ht]
\centering
\includegraphics*[width=\textwidth]{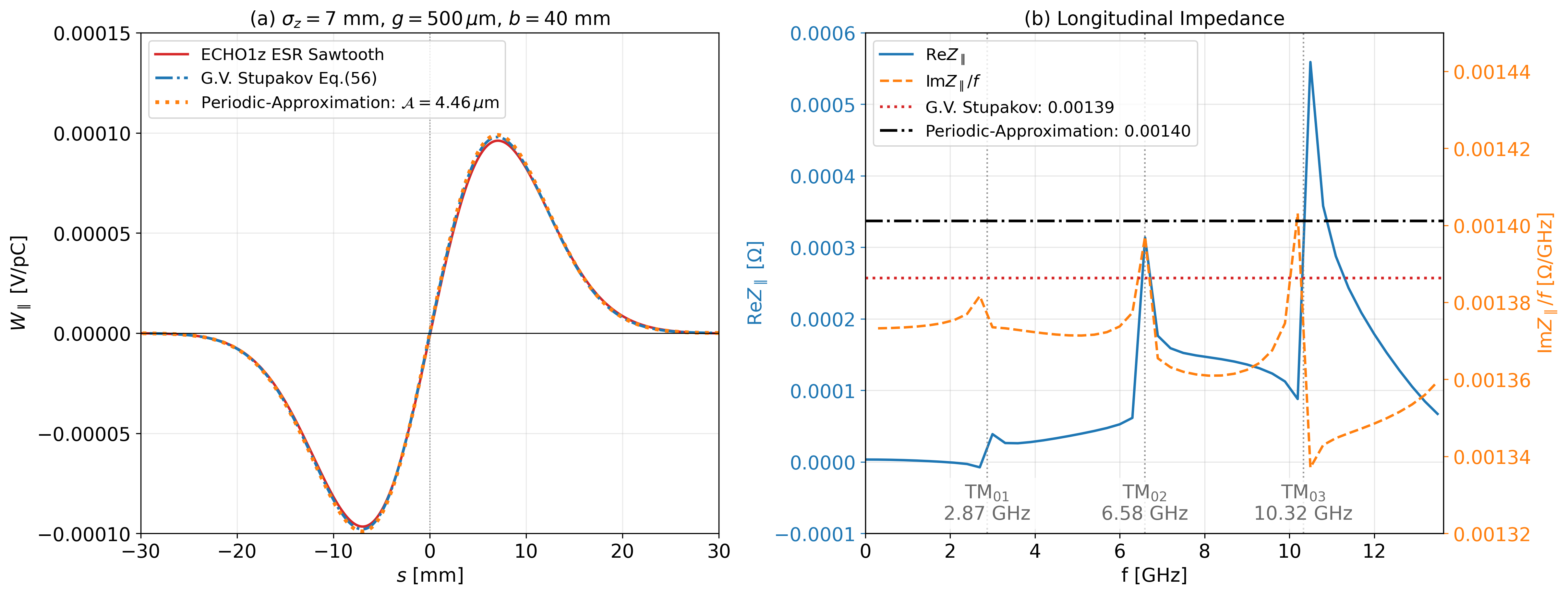}
\caption{Numerically calculated longitudinal short-range wake potential and impedance of the reference sawtooth geometry. 
(a) Longitudinal wake potential calculated using ECHOz1 and 
compared with the analytical predictions based on the independent 
triangular-mask approximation [Eq.~(56) of Stupakov] and the 
periodic approximation with an effective inductive depth of 
$\mathcal{A}=4.46\,\mu\mathrm{m}$. 
(b) Real part of the longitudinal impedance (left axis, blue) 
and imaginary part of the longitudinal impedance normalized 
by frequency (right axis, orange). Horizontal lines indicate 
the analytical low-frequency values. Vertical gray lines 
indicate the cutoff frequencies of the $\mathrm{TM}_{01}$, 
$\mathrm{TM}_{02}$, and $\mathrm{TM}_{03}$ modes in a smooth 
circular beam pipe. The numerical model consists of 20 
corrugation periods, corresponding to a total corrugated 
length of $\ell=10\,\mathrm{mm}$.}
\label{fig:sawtooth_wake_theory_impedance}
\end{figure*}

Figure~\ref{fig:sawtooth_wake_theory_impedance}(a) compares the longitudinal wake potential simulated with ECHOz1 with Eq.~\eqref{eq:long_wake} for the two effective depths of Eq.~\eqref{eq:inductive_depth_values}. The simulated wake potential has the predicted derivative-of-Gaussian shape, with extrema at $s=\pm\sigma_z$. The impedance in Fig.~\ref{fig:sawtooth_wake_theory_impedance}(b) is extracted from the simulated longitudinal wake potential in Fig.~\ref{fig:sawtooth_wake_theory_impedance}(a) by its Fourier transform. To obtain sufficient frequency resolution in the calculated impedance, the long range wake potential is computed over a longitudinal distance of 1~m. Therefore, the frequency-bin spacing is approximately $0.3\,\mathrm{GHz}$, and the displayed range extends to $13.63\,\mathrm{GHz}$. In Fig.~\ref{fig:sawtooth_wake_theory_impedance}(b), the smooth-pipe $\mathrm{TM}_{01}$, $\mathrm{TM}_{02}$, and $\mathrm{TM}_{03}$ cutoff frequencies are $2.87$, $6.59$, and $10.32\,\mathrm{GHz}$, respectively. These markers provide frequency references for interpreting the numerical spectrum; they do not, by themselves, identify resonances of the corrugated structure.

\begin{figure*}[!ht]
\centering
\includegraphics*[width=\textwidth]{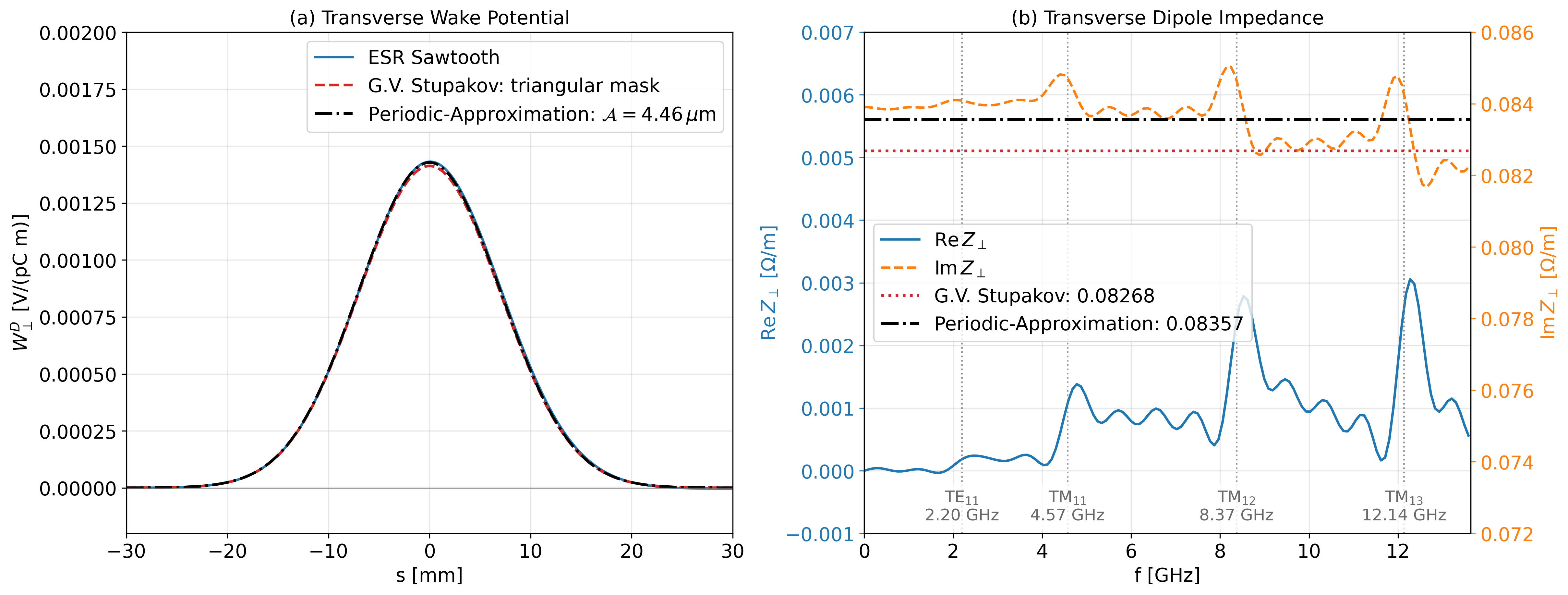}
\caption{Transverse dipole wake potential and impedance of the reference
sawtooth structure ($\ell=10\,\mathrm{mm}$, $\sigma_z=7\,\mathrm{mm}$). 
(a) Transverse dipole short-range wake potential calculated with ECHOz2 and
compared with Eq.~\eqref{eq:wake_potential_dipole} for
$\mathcal{A}_{\triangle}=4.41\,\mu\mathrm{m}$ and
$\mathcal{A}_{\mathrm{PA}}=4.46\,\mu\mathrm{m}$. (b) Real and imaginary parts
of the transverse dipole impedance, shown with the sign reversed relative to
Eq.~\eqref{eq:transverse_impedance}. Horizontal lines indicate the analytical
low-frequency values. Vertical lines mark the smooth-pipe dipole cutoff
frequencies.}
\label{fig:ESR_transverse_wake_and_impedance}
\end{figure*}

Figure~\ref{fig:ESR_transverse_wake_and_impedance}(a) compares the transverse
dipole wake potentials simulated with ECHOz2 and
Eq.~\eqref{eq:wake_potential_dipole} for the two effective depths. Both the numerically
simulated and analytical wake potentials follow the Gaussian bunch profile, with
the maximum at the bunch center. In the analytical model the transverse
impedance is purely inductive, with $\operatorname{Re}Z_\perp=0$ and a
frequency-independent $\operatorname{Im}Z_\perp$
[Eq.~\eqref{eq:transverse_impedance}].
The simulated impedance in Fig.~\ref{fig:ESR_transverse_wake_and_impedance}(b)
agrees with this inductive behavior below the cutoff frequency of the $\mathrm{TE}_{11}$ mode 
($f_c=2.20\,\mathrm{GHz}$), while above the cutoff frequency it shows a resonant structure
that is not described by the low-frequency model.

\begin{table}[htbp]
\centering
\caption{Simulated and analytical peak wake potentials and low-frequency
impedances for the reference structure ($\ell=10\,\mathrm{mm}$,
$\sigma_z=7\,\mathrm{mm}$). Transverse quantities are normalized by the source
offset. The subscript 0 denotes the low-frequency limit $f\to0$.}
\label{tab:wake_impedance_comparison}
\small
\begin{tabular}{lcccc}
\hline
Model
& $|W_\parallel|_{\max}$
& $\big|\operatorname{Im}Z_\parallel(f)/f\big|_0$
& $|W_\perp^D|_{\max}$
& $|\operatorname{Im}Z_\perp(f)|_0$ \\
& $[10^{-5}\,\mathrm{V/pC}]$
& $[m\Omega/\mathrm{GHz}]$
& $[m\mathrm{V/pC/m}]$
& $[10^{-2}\,\Omega/\mathrm{m}]$ \\
\hline
ECHO
& $9.611$ & $1.373$ & $1.432$ & $8.391$ \\
Stupakov ($\mathcal{A}_{\triangle}$)
& $9.792$ & $1.386$ & $1.413$ & $8.268$ \\
PA ($\mathcal{A}_{\mathrm{PA}}$)
& $9.897$ & $1.401$ & $1.428$ & $8.357$ \\
\hline
\end{tabular}
\end{table}

Table~\ref{tab:wake_impedance_comparison} summarizes the numerically simulated and
analytical results. For both the longitudinal and the transverse dipole
response, the simulated peak wake potentials and low-frequency impedances
agree with the two analytical estimates to within a few percent, which is
comparable to the difference between the two estimates themselves. The
simulations therefore confirm the inductive behavior of the sawtooth wall at
low frequency, and both effective-depth models provide reliable estimates for
the geometry and bunch length considered here.

\subsection{Loss Factor and Kick Factor}

The loss and kick factors are listed in Table~\ref{tab:loss_kick_comparison}.
Since the analytical longitudinal wake potential is purely inductive and
antisymmetric, the analytical loss factor vanishes,
$k_\parallel=0$. The simulated loss factor is
nonzero but negligible: it is less than $1\%$ of the peak longitudinal wake potential and arises from $\operatorname{Re}Z_\parallel$ above the
$\mathrm{TM}_{01}$ cutoff, outside the inductive approximation. The simulated
transverse dipole kick factor agrees with both analytical estimates, and the
simulated values also satisfy the relation
$|W_\perp^D|_{\max}=\sqrt{2}\,k_\perp^D$ [Eq.~\eqref{eq:kick_factor}].

\begin{table}[htbp]
\centering
\caption{Longitudinal loss factor and transverse dipole kick factor for the
reference structure ($\ell=10\,\mathrm{mm}$, $\sigma_z=7\,\mathrm{mm}$).}
\label{tab:loss_kick_comparison}
\small
\begin{tabular}{lcc}
\hline
Model
& $k_\parallel$
& $k_\perp^D$ \\
& $[\mathrm{V/pC}]$
& $[\mathrm{mV/pC/m}]$ \\
\hline
ECHO
& $5.8\times10^{-7}$ & $1.014$ \\
Stupakov ($\mathcal{A}_{\triangle}$)
& $0$ & $0.999$ \\
PA ($\mathcal{A}_{\mathrm{PA}}$)
& $0$ & $1.010$ \\
\hline
\end{tabular}
\end{table}

\section{Conclusion} \label{sec:conclusion}

The numerical calculations of the longitudinal and transverse 
dipole wake potentials and impedances of a sawtooth-corrugated 
round beam pipe have been benchmarked against two low-frequency 
analytical approximations. For the reference geometry and bunch 
length considered in this work, the numerical and analytical 
results agree within a few percent, demonstrating that both 
effective-inductive-depth models provide reasonable estimates 
of the beam coupling impedances in the low-frequency regime.

The numerical calculations reproduce the inductive behavior 
predicted by the analytical models. The approximately linear 
dependence of the wake potentials on the corrugated length, 
observed for the range of structure lengths investigated, 
provides a basis for estimating the cumulative impedance 
contribution of extended corrugated structures. The 
low-frequency analytical expressions can therefore be used 
for preliminary estimates of the contribution of surface 
corrugations to the overall accelerator impedance budget.

The applicability of the analytical models is limited by 
the assumptions underlying their derivation. In particular, 
the independent triangular-mask approximation neglects the 
electromagnetic interaction between adjacent corrugations 
and assumes small wall slopes. Furthermore, the purely 
inductive approximation does not describe the oscillatory 
wake contributions and the nonzero real part of the 
longitudinal and transverse dipole impedances observed 
in the numerical calculations. 
The evaluation of the associated beam-induced energy loss 
requires numerical calculations beyond the low-frequency 
approximation. Further mesh refinement is also required 
to quantify the numerical discretization error.

The present study establishes a reference benchmark for 
subsequent numerical investigations of more complex vacuum 
chamber geometries. Of particular interest are nonaxisymmetric 
vacuum chambers with sawtooth corrugations extending over 
selected portions of the chamber surface. The effects of 
the chamber cross section, transverse extent of the 
corrugated surface, and total corrugated length on the 
longitudinal and transverse beam coupling impedances will 
be addressed in a separate study.


\section{Acknowledgments} \label{sec:acknowledgments}
This work is supported by the U.S. Department of Energy (DOE) Office of Nuclear Physics under Award Number DE-SC0023518. This work is also supported by Brookhaven Science Associates, LLC under Contract No. DE-SC0012704, and by the DOE Office of Science.

\bibliography{apssamp}

\bibliographystyle{elsarticle-num} 

\end{document}